\documentclass[conference]{IEEEtran}

\usepackage[svgnames,dvipsnames]{xcolor}   
\usepackage{svg}
\usepackage{algorithm}
\usepackage{algpseudocode}
\usepackage[figuresright]{rotating}
\usepackage{graphicx}
\usepackage{booktabs}
\usepackage{array}
\usepackage{tcolorbox}
\usepackage{multirow}
\usepackage{tikz}
\usepackage{float}
\usepackage{pgfplots}
\pgfplotsset{compat=1.18}
\usepgfplotslibrary{groupplots}
\usepackage{longtable}
\usepackage{amsmath,amssymb}
\usepackage{comment}     
\usepackage{array}      
\usepackage{tabularx}   
\usepackage{booktabs}   
\usepackage{cite}
\usepackage{url}
\usepackage[colorlinks=true, linkcolor=OliveGreen, urlcolor=Fuchsia, citecolor=blue,breaklinks=true]{hyperref}
\usepackage{balance}

\usepackage{enumitem}
\setlist[enumerate]{leftmargin=*}

\usepackage{listings}
\definecolor{gray}{rgb}{0.5,0.5,0.5}
\definecolor{mauve}{rgb}{0.58,0,0.82}
\definecolor{lightgrey}{rgb}{0.9,0.9,0.9}
\definecolor{darkgreen}{rgb}{0,0.6,0}

\newcommand{\pw}[1]{2^{#1}}
\newcommand{\hx}[1]{\texttt{#1}}
\newcommand{\ulptf}{g_{\mathrm{tf32}}}

\newcommand{\neab}[0]{{n_{\mathrm{eab}}}}

\definecolor{matlabblue}{RGB}{0,0,255}
\definecolor{matlabgreen}{RGB}{34,139,34}
\definecolor{matlabpurple}{RGB}{160,32,240}
\definecolor{matlabgray}{RGB}{128,128,128}
\definecolor{matlabbg}{RGB}{255,255,255}
\definecolor{mypink}{RGB}{255,105,180}

\usetikzlibrary{positioning,arrows.meta,fit,calc,backgrounds}

\makeatletter
\newcommand{\wideinput}[1]{\begingroup
  \renewenvironment{figure}[1][t]{\@dblfloat{figure}[t]}{\end@dblfloat}%
  \renewenvironment{table}[1][t]{\@dblfloat{table}[t]}{\end@dblfloat}%
  \input{#1}\endgroup}
\makeatother

\newif\ifShowCorrections
\ShowCorrectionstrue
\ifShowCorrections
\usepackage[normalem]{ulem}
\definecolor{forgreen}{rgb}{0,0.6,0}
\definecolor{orange}{RGB}{255,140,0}
\definecolor{skyblue}{RGB}{100, 150, 235}

\newenvironment{mmc}{\begin{quote}\color{ForestGreen}\small\sf{$\clubsuit$~MM~}}{\end{quote}}

\newcommand{\swc}[1]{{\color{orange}[#1]}}
\else

\newcommand{\mmc}[1]{}

\newcommand{\swc}[1]{}
\fi

\newif\ifreview
\reviewfalse
\begin{document}

\title{Accurate Models of Intel XMX and Xeon AMX Floating-Point Matrix Multipliers}

\ifreview
  \author{\IEEEauthorblockN{Anonymous Author(s)}
          \IEEEauthorblockA{ARITH 2027}}
\else
  \author{
    \IEEEauthorblockN{Faizan A. Khattak and Mantas Mikaitis}
    \IEEEauthorblockA{School of Computer Science, University of Leeds, Leeds, UK\\
      f.a.khattak@leeds.ac.uk
      }
  }
\fi

\maketitle

\begin{abstract}
Bit-accurate models of NVIDIA tensor cores and AMD matrix cores, built by
numerical feature testing, show that the numerics of these units differ
between vendors and between generations. The Xe Matrix Extensions (XMX)
cores of Intel GPUs are not documented. We apply feature-targeted test
vectors to the XMX cores of the Intel Data Center GPU Max~1550 (used in Argonne National Lab's Aurora machine) and to the
Advanced Matrix Extensions (AMX) of 4th- to 6th-generation Intel Xeon
processors. With bf16 and fp16 inputs, the XMX cores accumulate pairs of
products in two interleaved chains, keep four extra alignment bits, round
each aligned term down, and join the chains with a correctly rounded
addition. With tf32 inputs, they truncate the inputs and add one product
per step. The AMX units accumulate even- and odd-indexed products in two
chains of fp32 fused multiply-adds. We build
bit-accurate models of both units and validate them on large random
ensembles, using Bayesian bounds to quantify the
probability of an undetected mismatch. Finally, using the models, we compare the XMX cores
with NVIDIA and AMD matrix cores, in long dot products with non-negative terms.
\end{abstract}


\section{Introduction}
\label{sec:intro}

Hardware matrix multipliers have become the main source of floating-point
throughput in modern processors. NVIDIA tensor cores, AMD matrix cores,
Intel Xe Matrix Extensions (XMX) on Intel GPUs and Intel Advanced Matrix
Extensions (AMX) on Intel Xeon CPUs all compute
$D = AB + C$, with low-precision inputs $A$ and $B$ (fp8, fp16, bfloat16 (bf16),
TensorFloat32 (tf32)) and, typically, fp32 accumulation ($C, D$).
They were designed for
deep learning, but are increasingly used in scientific computing, for
example in mixed-precision iterative refinement and in the emulation of
higher-precision matrix multiplication from low-precision words~\cite{bhlm20,mami25}.

Matrix multipliers are not governed
by IEEE~754~\cite{ieee19}, leaving dot products
implementation-defined. Vendors make different design choices and document
them only partly, if at all, which affects reproducibility, rounding error
analysis~\cite{bhlm20}, and
algorithms that rely on the error behaviour of the unit, such as multi-word
arithmetic~\cite{mami25}. 
Determining these
features experimentally follows the Paranoia tradition for IEEE~754 compliance,
later adapted to GPUs~\cite{hillesland2004paranoia} and FPGA
cores~\cite{tan2012fpgaparanoia}. For matrix multipliers, Hickmann and
Bradford~\cite{hibr19} studied the NVIDIA V100 tensor cores, Fasi
et al.~\cite{fhmp21} characterised the V100, T4 and A100 with hand-crafted
test vectors, Li et al.~\cite{llfs24} introduced feature-targeted tests for
NVIDIA and AMD accelerators, Valpey et al.~\cite{vlpg25} generated test
vectors from an SMT formalisation of three NVIDIA generations, and Khattak and Mikaitis~\cite{khmi25} parameterized the test vectors via generalised input/output precisions.

Combining such tests with randomized validation,
bit-accurate models have been built for NVIDIA tensor
cores~\cite{fkmm_nvidia_tc} and AMD matrix cores~\cite{khattak2026amd},
refined until they agree with the hardware bit for bit on $10^7$ random inputs
per configuration and released in the MATLAB Tensor Core
library~\cite{matlabtensorcore}; independently, Xie et
al.~\cite{xie25_mmasim} presented MMA-Sim, a bit-accurate model of eight
NVIDIA and three AMD architectures.

Intel matrix units have not been characterised in this way.
To the best of our
knowledge, the numerical behaviour of XMX engines on the Intel GPUs is not publicly documented: 
Intel's vISA specification~\cite{igc-dpas} describes \emph{dot product accumulate systolic} (DPAS) only as a
serial systolic chain of eight stages, each adding two products (one for
tf32) to an fp32 accumulator, and says nothing about implementation and numerical features.
For
AMX on Xeon CPUs, the instruction reference gives pseudocode that states accumulates even- and odd-indexed products separately,
with round-to-nearest-even and flushing of subnormals~\cite{intel-sdm}, but
this description has not been checked against the hardware bit for bit.
Neither have we assumed this in our work in testing for numerical features.

We use the Intel Data Center GPU Max~1550, also known as Ponte
Vecchio (PVC), which is based on the Xe-HPC architecture and contains XMX
engines.
This GPU is used in the nodes of the Aurora, a Top 4 machine on the TOP500 list\footnote{\url{https://top500.org/lists/top500/list/2026/11/}}, hosted at the Argonne National Lab.
XMX engines also appear in Intel's integrated (Lunar Lake,
Panther Lake), discrete (Arc A- and B-series) and data-centre (Flex
Series) GPUs of the Xe-HPG, Xe2 and Xe3 generations, and in the
forthcoming Xe3P data-centre GPU. All of them execute DPAS through the
same SYCL \texttt{joint\_matrix} interface, so our test vectors are applicable for the input formats
each GPU supports. 
For AMX, we used 4th- to 6th-generation
Intel Xeon Scalable processors.

We report the numerical features of the XMX and AMX units
and provide bit-accurate MATLAB models of both, validated against the
hardware on large random input ensembles, with Bayesian bounds on the
probability of a mismatch. Finally, we compare the XMX units with NVIDIA
and AMD matrix cores, both feature by feature and via a experiment of bias in long dot
products.
The models are available.\footnote{\url{https://github.com/north-numerical-computing/MATLAB-tensor-core}}

\section{Notations and Definitions}
\label{sec_notation}

A matrix multiply--accumulate (MMA) operation computes $D = AB + C$, where
$A \in \mathbb{R}^{m\times k}$ and $B \in \mathbb{R}^{k\times n}$ are the
input matrices, and $C, D \in \mathbb{R}^{m\times n}$ are the accumulator
and output matrices, respectively. As in earlier numerical feature
detection work~\cite{fhmp21,llfs24}, we analyse a single element of $D$. Omitting the subscripts,
\begin{equation}
  \label{eq:inner}
  d = \sum_{\ell=0}^{k-1} a_{\ell} b_{\ell} + c
    = \sum_{\ell=0}^{k-1} p_{\ell} + c,
\end{equation}
where $p_{\ell} = a_{\ell} b_{\ell}$.
The inner product~\eqref{eq:inner} can be implemented in hardware in a
variety of ways~\cite{mika24,fkmm_nvidia_tc,tenc09,aldi25}, often with a
multi-term floating-point adder~\cite{fkmm_nvidia_tc,xie25_mmasim,khattak2026amd}.
Such an adder aligns the significands of the terms to the largest
exponent and keeps $\neab$ extra alignment bits below the last bit of an
fp32 significand. The products may be normalised before alignment or kept
unnormalised, and $c$ may be added together with the products (early
accumulation) or to their sum (late accumulation).
For simplified representation of the test vectors, we denote $g=2^{-23}$, $h=g/2$ and $\ulptf=2^{-10}$. 
The exponent and significand of a floating point element $a_i$ are denoted as $e_{a_i}$ and $s_{a_i}$, respectively.

\section{Methodology for Deriving Models}
\label{sec:method}

We determine the numerical features of each matrix unit with targeted test
vectors, following the methodology developed in~\cite{fkmm_nvidia_tc,khattak2026amd}.
Each test vector is designed so that the outputs of potential models
differ, for example by placing a tie or a single bit just below the
precision of the output. The
outcomes of these tests yield an approximate model.
We then compare the model with the hardware on a randomized test suite. If
mismatches reveal a feature that the targeted tests did not capture, we
design targeted tests to identify it, refine the model, and repeat the process
until no mismatches remain.

\section{Results}

\subsection{Intel Max 1550 GPU}
XMX engine executes DPAS
instructions on systolic arrays~\cite{intel-optguide}.
In the assembly,
\texttt{dpas.8x8} has a systolic depth of 8 and a repeat count of 8. 
The systolic depth is the
number of pipeline stages: each stage adds the dot product of two elements
for bf16/fp16, or of one for tf32, to an fp32 accumulator and passes
the result to the next stage, so one DPAS covers $k=16$ (bf16, fp16) or
$k=8$ (tf32) products~\cite{igc-dpas}.
The repeat count is the number of rows $m$ of the tiles of $A$, $C$ and
$D$ that the instruction processes, all with the same tile of $B$. 
The repeat count $m$ does not impact the numerical results, neither does the value of $n$, and therefore we do not further address it.
The only supported output format for fp16/bf16/tf19 is fp32. 

\begin{table}[htbp]
\centering
\caption[XMX tile shapes reported by the SYCL runtime]%
        {XMX tile shapes ($m\times n\times k$) reported by the SYCL runtime on
         the Intel Data Center GPU Max 1550.}
\label{tab:matrix-combinations}
\smallskip
\small
\begin{tabular}{@{}llcccc@{}}
\toprule
$A$, $B$ & $C$, $D$ & $m$ & $n$ & $k$ & elements per 32-bit \\
\midrule
int8 / uint8 & int32 & $1\dots8$ & 16 & 32 & 4 \\
fp16 & fp32 & $1\dots8$ & 16 & 16 & 2 \\
bf16 & fp32 & $1\dots8$ & 16 & 16 & 2 \\
tf32 & fp32 & $1\dots8$ & 16 & 8  & 1 \\
\bottomrule
\end{tabular}

\medskip
\begin{minipage}{0.92\linewidth}\footnotesize
Sizes as returned by the runtime query.\footnotemark{} Each shape is one
\texttt{dpas.8x8} instruction: systolic depth 8 with one 32-bit word per
operand and stage, so $k = 8 \times (32/\text{element bits})$. $n=16$ is the
sub-group width and $m\le8$ the repeat count. Only int32 and fp32 accumulators are offered.
\end{minipage}
\end{table}
\footnotetext{Obtained with the SYCL \texttt{joint\_matrix} device query
\texttt{dev.get\_info<sycl::ext::oneapi::experimental::\allowbreak
info::device::matrix\_combinations>()}, which returns, for each supported
combination, the element types (\texttt{atype}, \texttt{btype}, \texttt{ctype},
\texttt{dtype}) and the sizes \texttt{msize}, \texttt{nsize}, \texttt{ksize}.
A size of 0 means that size is a range up to \texttt{max\_msize},
\texttt{max\_nsize} or \texttt{max\_ksize}; on PVC this is the case for $m$,
with maximum 8.}

\subsubsection{\textbf{bf16}}
The supported inner dimension $k$ for a single DPAS instruction on this GPU is
listed in Table~\ref{tab:matrix-combinations}.
We list all the tests with the targeted input vectors, on which XMX engines were tested, and candidate outputs.
\begin{enumerate}
  \item\label{it:prod-ovf} \textbf{Product overflow.}
        With $p_0=\pw{70}\cdot\pw{70}$ and $p_1=-\pw{70}\cdot\pw{70}$, we
        obtain $d=0$. Each product $\pw{140}$ lies above the fp32 range, so
        products exact, without overflow, because an effective subtraction takes place to produce zero.
  \item\label{it:special} \textbf{Special inputs.}
        We tested the following inputs, with all other elements set to zero:
\begin{itemize}
  \item $a_0=\pm\infty$, $b_0=1$, so $p_0=\pm\infty$: $d=\pm\infty$, with the
        sign of $p_0$;
  \item $p_0=+\infty$ and $p_1=-\infty$: $d$ is NaN;
  \item $a_0=\infty$, $b_0=0$: $d$ is NaN;
  \item $a_0$ or $b_0$ NaN: $d$ is NaN;
  \item $c=\pm\infty$ with finite products: $d=\pm\infty$; with a product
        of the opposite infinity, $d$ is NaN;
\end{itemize}
Every NaN result is the same negative quiet NaN \hx{0xFFC00000},
whatever the sign or payload of the input.

  \item\label{it:rounding} \textbf{Rounding mode.}
        With $c=1$ and $p_0=1.5g$, that is, the tie $1+g+h$ between $1+g$ and
        $1+2g$, we obtain $d=1+2g$; and with the negated inputs we get
        $d=-(1+2g)$. With the tie $\pm(1+h)$ between $\pm1$ and $\pm(1+g)$, we
        obtain $d=\pm1$. Ties are thus rounded to the floating-point number with even significand, upwards
        or downwards in magnitude and on both axes, which rules out directed
        rounding, ties away from zero and ties to odd: the output is rounded
        to nearest, ties to even (RNE)~\cite{ieee19}.

  \item\label{it:subnormals} \textbf{Subnormals.}
        With $c=\pw{-127}$ and $p_{\ell}=0$ for all $\ell$, we obtain $d=0$.
        With $c=\pw{-127}$ and $p_0=\pw{-127}\cdot b_0$, where $b_0$ is a
        nonzero normal number, we obtain $d=0$.
        With $c=0$ and $p_0=\pw{-65}\cdot\pw{-65}$, whose inputs are normal,
        the output is also $0$.
        This shows that bf16 subnormal inputs, a subnormal $c$ and
        subnormal outputs are flushed to zero~(FTZ).

  \item\label{it:three-terms} \textbf{Three terms in one addition.}
        Permuting $1$, $h$ and $h$ among $c$, $p_0$ and $p_1$ gives $d=1+g$ in
        all cases, so the three terms are added exactly.
        With $c=1$ and $p_{\ell}=h$ at $\ell=0$ and at $\ell=i$, we obtain
        $d=1+g$ for $i=1$ and $d=1$ otherwise. Hence each step adds two
        products to the accumulator, an FMA size~\cite{fkmm_nvidia_tc} of~$2$.

  \item\label{it:align} \textbf{Extra alignment bits.}
        Building on test~\ref{it:three-terms}, we determine the number of extra
alignment bits in a three-term addition. The inputs are $c=1$, $p_0=h$ and
$p_1=h\cdot\pw{-i}$ for $i=1,2,\dots,126$. The exact sum lies just above the
tie $1+h$, so $d=1+g$ as long as $p_1$ contributes. For $i\ge4$
we get
$d=1$, so $p_1=\pw{-24-i}$ is lost once it is smaller than $\pw{-27}$.
Hence, with the largest term equal to $1$, the addends (or aligned significands) keep 27 fractional
bits, that is, $\neab=4$ extra alignment bits beyond the 23 of fp32.
With the
signs reversed, $c=-1$, $p_0=-h$ and $p_1=-h\cdot\pw{-i}$, we get
$d=-(1+g)$ for all $i$ up to $i=127$, where the input $\pw{-i}$ is a bf16
subnormal and is flushed. Although $p_1$ lies entirely below $\pw{-27}$, it still lowers the sum:
rounded toward $-\infty$ to 27 fractional bits, it becomes $-\pw{-27}$
rather than $0$. This asymmetry shows that the aligned significands are
rounded toward $-\infty$, which is what truncating them in two's
complement would give.

  \item\label{it:below-grid} \textbf{Bits below extra alignmenit bits.}
      The asymmetry in test~\ref{it:align} suggests that the aligned
significands are rounded down to 27 fractional bits. To confirm this, we
set $c=h+\pw{-27}$, $p_0=1$ and $p_1=-\pw{-27-i}$. Then $c$ fits, when added to $p_0=1$,
in 27
fractional bits, but $p_1$ does not for $i\ge1$. We obtain $d=1$ for all
$i\le126$. Rounded down, $p_1$ becomes $-\pw{-27}$, which cancels the
$\pw{-27}$ in $c$ and leaves the tie $1+h$, which rounds to even. If $p_1$
were rounded toward zero instead, it would be discarded and $d$ would be
$1+g$. At $i=127$, the input $\pw{-i}$ is a bf16 subnormal and is flushed.
To determine whether this rounding is applied to each term or to the sum,
we set $c=h+\pw{-28}$, $p_0=1$ and $p_1=\pw{-28}$. The two $\pw{-28}$
terms sum to $\pw{-27}$, so if only the sum were rounded down, or if a
sticky bit were kept, $d$ would be $1+g$. We obtain $d=1$, so each term is
rounded down on its own, and there is no sticky bit.

  \item\label{it:denorm-prod} \textbf{Denormalised products.}
        We set $c=g$, $p_0=2.25$ and $p_1=h\cdot\pw{-i}$, so that $p_0+c$ is a
tie and $d$ rounds up only if $p_1$ contributes. We form $p_0$ either as
$1.5\times1.5$, with $e_a+e_b=0$, or as $2.25\times1$, with $e_a+e_b=1$.
In the first case $p_1$ is lost from $i=4$, and in the second from $i=3$.
The same product $2.25$ thus keeps one more bit, down to $\pw{-27}$ instead
of $\pw{-26}$, when it is formed with $e_a+e_b=0$, i.e.\ with significand
$2.25\in[2,4)$, than with $e_a+e_b=1$, i.e.\ with significand
$1.125\in[1,2)$. Hence the alignment uses $e_a+e_b$, and the products are
not normalised before they enter the accumulation stage.

  \item\label{it:tiny-prod} \textbf{Tiny product below the fp32 range.}
        With $c=\pw{-126}$ and $p_0=\pw{-65}\cdot\pw{-65}$, we obtain
        $d=\pw{-126}+\pw{-130}$, so the product $\pw{-130}$ is kept exactly.
        The zero obtained for the same product in Test~\ref{it:subnormals}
        therefore comes from flushing the subnormal result, not the product.

  \item\label{it:res-ovf} \textbf{Overflow of the result.}
        We tested $\pw{127}+\pw{127}$,
        FLT\_MAX\footnote{FLT\_MAX$\,=(2-\pw{-23})\cdot\pw{127}$.}$\,+\,\pw{103}$
        and FLT\_MAX$\,+\,\pw{102}$, which give $+\infty$, $+\infty$ and
        FLT\_MAX, respectively. The second sum is a tie that RNE
        rounds up,
        so a result that rounds above FLT\_MAX overflows to $\infty$.

  \item\label{it:chains} \textbf{Steps and chains.}
        With $c=1$ and $p_{\ell}=p_{\ell+1}=h$, the output is exact ($d=1+g$)
        only for even $\ell$. 
        Hence the steps, in which the products are
        accumulated and rounded to the output precision, are
        $\{0,1\},\{2,3\},\dots$.
        To find where $c$ enters within one DPAS ($k=16$), we set $c=h$ and,
        for even $\ell$, $p_{\ell}=1$ and $p_{\ell+1}=h$. We obtain $d=1+g$ for
        $\ell\in\{0,4,8,12\}$ and $d=1$ for $\ell\in\{2,6,10,14\}$. Hence $c$
        is the starting value of chain $X$ (steps with $\ell\equiv0\pmod 4$),
        while chain $Y$ starts from zero rather than from the result of
        chain~$X$; the two chains are combined only at the end.
        Furthermore, with $c=0$ and the inputs $h$, $h$, then $1$ placed in
        successive steps of chain $X$, and likewise in chain $Y$, we obtain
        $d=1+g$ in both cases, so each chain runs forward i.e. the ordering is $((h+h)+1)$.
        Lastly, we set the output of chain $X$ to $1$, either by $c=1$ or by
        $p_{\ell}=1$ for any $\ell\in\{0,4,8,12\}$, and the output of chain $Y$
        to $h+\pw{-30}$ by $p_2=h$ and $p_3=\pw{-30}$. In a third case we
        exchange the roles of the chains: $X=h+\pw{-30}$ by $p_0=h$ and
        $p_1=\pw{-30}$ ($c=0$), and $Y=1$ by $p_2=1$.
        All three cases give $d=1+g$. 
        Since $\pw{-30}$ lies beyond $27$ fractional bit range and should be dropped if the accumulation of the chains was performed in the same 27-bit accumulator as determined in step 6. Since this is not the case, the join of $X$ and $Y$
        is a correctly rounded addition.
        Together, these tests rule out both sequential FMA chains and pairwise
        summation (as in CDNA2 matrix cores~\cite{khattak2026amd}), as well as a
        single multi-term addition of all $k$ products and $c$, as in NVIDIA
        tensor cores~\cite{fkmm_nvidia_tc}.

  \item\label{it:cancel} \textbf{Cancellation.}
        We set $c=1$, $p_0=-1$ and $p_1=\pm\pw{-i}$ for $i=\{26,27,28,30\}$, so
        that the exact result $d=p_1$ is representable in fp32.
        We obtain the exact result for $i\le27$. Below that, $p_1=\pw{-i}$
        gives $d=0$ and $p_1=-\pw{-i}$ gives $d=-\pw{-27}$.
        The alignment of significands takes place w.r.t. maximum exponent $e_{\max}$ which is $0$ in this case, and $p_1$ is rounded down to $27$ fractional bits at alignment
        (Items~\ref{it:align} and~\ref{it:below-grid}) and the lost bits are
        not recovered. 
        Hence the result can have
        a large relative error under cancellation.

  \item\label{it:cancel-chains} \textbf{Cancellation across chains.}
        We set $c=1$ and place $-1-\pw{-30}$, as the two products $-1$ and
        $-\pw{-30}$, in one step of chain $Y$ or of chain $X$.
        We obtain $d=0$ and $d=-\pw{-27}$, respectively.
        In chain $Y$, which starts from zero, the step gives $-1-\pw{-27}$,
        which rounds to $-1$ in fp32 before the join, so the cancellation
        $1+(-1)$ leaves $0$. In chain $X$, $c$ and both products are added in
        the same step, so the cancellation happens
        before rounding to fp32 and
        leaves $-\pw{-27}$, as in Item~\ref{it:cancel}.
        Hence the same inputs give different results depending on which chain
        they enter.
        \item \textbf{Exponent of zero accumulator.}\label{it:zero-acc}
        Let $p_0 = (1.5\times 2^{-63})(1.5\times 2^{-64}) = 1.125\times 2^{-126}$,
        so $e_{a_0}+e_{b_0}=-127$, and $p_1 = (1.0625\times 2^{-75})(2^{-75}) = 2^{-150}+2^{-154}$,
        with $c=\pm 0$. 
        If $c=0$ is ignored, $e_{\max}=-127$ and $p_1$ is exact,
        so $d = 1.125\times 2^{-126}+2^{-149}$. 
        If $c=0$ exponent is
        $-126$, with $e_{\max}=-126$ the $2^{-154}$ bit is dropped and the sum rounds to even, giving
        $d = 1.125\times 2^{-126}$. The GPU returns the first value, also with the products $p_\ell$ at $\ell=\{2,3\}$
        As a control, $c=2^{-126}$ with $p_0=2^{-127}$ gives
        $1.5\times 2^{-126}$, so the $2^{-154}$ bit is dropped. Hence a zero
        accumulator, whether it is $c$ or the start of chain~Y, does not affect $e_{\max}$. 
      This feature is not as obvious as it may seem: in AMD CDNA~3 matrix
cores, a zero accumulator $c$ takes part in the alignment as if its
exponent were $-126$, the exponent of the smallest normal fp32
number~\cite{khattak2026amd}, so it can raise $e_{\max}$ and cause bits of
small products to be lost. The test below shows that the XMX cores, by
contrast, ignore a zero accumulator when choosing $e_{\max}$.
\item \textbf{Rounding before flushing.} We set $c=\pw{-126}$, the smallest
      normal fp32 number, and $p_0=-\pw{-151}$ with $a_0=-\pw{-75}$ and
      $b_0=\pw{-76}$, both normal in bf16. The exact sum
      $\pw{-126}-\pw{-151}$ lies below $\pw{-126}$, halfway between
      $\pw{-126}-\pw{-150}$ and $\pw{-126}$ at 24-bit precision. We obtain
      $d=\pw{-126}$: the sum is first rounded to nearest, with ties to even,
      to a normal number, and is therefore not flushed. If the exact sum
      were flushed before rounding, or rounded down, the result would be 0.
\end{enumerate}



\begin{algorithm}[t]
\caption{One DPAS instruction (bf16/fp16 inputs, $k=16$) for one output
element. $\mathrm{RNE}(\cdot)$ rounds to fp32, ties to even}
\label{alg:dpas}
\begin{algorithmic}[1]
\Require $a,b\in\{\text{bf16},\text{fp16}\}^{16}$, $c\in\text{fp32}$
\Ensure $d\in\text{fp32}$, the accumulator $c$ of the next DPAS
\State Flush bf16 subnormal $a_\ell,b_\ell$ and a subnormal $c$ to zero
\State $e_{p_\ell}=e_{a_{\ell}}+e_{b_{\ell}}$,~$s_{p_\ell} \gets s_{a_\ell} s_{b_\ell}$:~ $\ell=0,\dots,15$
\State $X \gets c$, \quad $Y \gets 0$
  \Comment{chain heads}
\For{$j=0$ \textbf{to} $7$}
  \Comment{step $j$ takes $p_{2j},p_{2j+1}$}
  \State $\sigma \gets X$ if $j$ even, else $\sigma \gets Y$
  \State $e_{\max}=\max\{e_{\sigma},e_{p_{2j}},e_{p_{2j+1}}\}$ \Comment{$e_{\sigma=0}=-\infty$}
  \State Align $\{s_{\sigma},s_{p_{2j}},s_{p_{2j+1}}\}$ w.r.t. $e_{\max}$
  \State RD signficands to 27 frac. bits
    \Comment{$\neab=4$}
  \State $s_{\sigma}\gets~$acc. shifted. and rounded significands
  \State $\sigma \gets \mathrm{FTZ}(\mathrm{RNE}(s_{\sigma}\times 2^{e_{\max}}))$ 
  \State $X \gets \sigma$ if $j$ even, else $Y \gets \sigma$
\EndFor
\State $d \gets \mathrm{FTZ}(\mathrm{RNE}(X+Y))$
  \Comment{correctly rounded join}
\State \Return $d$
\end{algorithmic}
\end{algorithm}

The determined architecture is outlined in Algorithm~\ref{alg:dpas}.

\subsubsection{\textbf{fp16}}
With fp16 inputs, the XMX cores follow the same arithmetic model as with bf16
inputs.
The only difference
is the treatment of subnormal inputs: bf16 subnormal inputs are flushed to
zero, while fp16 subnormal inputs are used.
With $c=0$, the products
$\pw{-15}\cdot1$, $\pw{-20}\cdot\pw{-20}$ and $\pw{-24}\cdot4$, which involve
fp16 subnormals, are all returned exactly.
Since $c$ is fp32 for both input formats, a subnormal $c$ is flushed as
before ($c=\pw{-127}$ gives $d=0$).
In contrast, fp16 products cannot produce a subnormal result. The
smallest nonzero product is $\pw{-24}\cdot\pw{-24}=\pw{-48}$, and every
product is an integer multiple of $\pw{-48}$. Hence every nonzero sum of
products is also at least $\pw{-48}$ in magnitude, far above the fp32
subnormal range.

\subsubsection{\textbf{tf32}}

In this input format, $A$ and $B$ are stored as fp32 and read as tf32.
With tf32, one DPAS instruction covers $k=8$
(see Table~\ref{tab:matrix-combinations}).
The SYCL runtime reports the tile shape $m\le8$, $n=16$, $k=8$.

\begin{enumerate}
  \item\label{tf:conv} \textbf{Conversion of fp32 inputs to tf32.}
        We set $b_0=1$ and $a_0=1+0.75\ulptf$, $1+0.5\ulptf$, $1+1.5\ulptf$,
        $-(1+0.75\ulptf)$ and $1+g$.
        The output is $1$, $1$, $1+\ulptf$, $-1$ and $1$.
        The first result rules out rounding to nearest, the third rules out
        ties to even (which would give $1+2\ulptf$), and the fourth rules out
        rounding towards $-\infty$. Hence the low 13 bits of the fp32 input
        are dropped, i.e.\ the input is truncated towards zero.

  \item\label{tf:nan} \textbf{NaN inputs.}
        We input NaNs whose payload lies only in the low 13 bits
        (\hx{0x7F800001}, \hx{0x7F801000}, \hx{0xFF800001}), NaNs with payload
        in the tf32 bits (\hx{0x7F802000}, \hx{0x7FC12345}), and NaNs in $c$.
        The first three become $+\infty$, $+\infty$ and $-\infty$, because
        truncation (Item~\ref{tf:conv}) removes the payload. Similar behaviour of NaNs changing to Infs is detected in NVIDIA and AMD GPUs~\cite{fkmm_nvidia_tc,khattak2026amd,xie25_mmasim}.
        All other NaNs
        give \hx{0xFFC00000}: payload and sign are not kept.

  \item\label{tf:sub} \textbf{Subnormals.}
        As for bf16 (tests~\ref{it:subnormals} and~\ref{it:tiny-prod}),
        subnormal inputs, a subnormal $c$ and subnormal results are flushed to
        zero, while a product below the fp32 range is kept exactly.

    \item \textbf{Product overflow.}  We set $a_0=b_0=\pw{64}$, so that
      $p_0=\pw{128}$ exceeds the fp32 range, and $c=-\pw{127}$. We obtain $d=\pw{127}$, the exact value of
      $p_0+c$. Hence, as with bf16 and fp16, the product is not rounded or
      checked for overflow before the addition.

  \item\label{tf:round} \textbf{Rounding mode.}
        We set $c=\pm1$ and $p_{\ell}=\pm1.5g$, $\pm0.75g$ and $\pm0.5g$ for
        various values of $\ell$.
        We obtain $d=\pm(1+2g)$, $\pm(1+g)$ and $\pm1$, respectively. The
        first and third inputs are ties, rounded to the even neighbour upwards
        and downwards, and the second is rounded to nearest on both axes:
        the output is rounded via RNE.

  \item\label{tf:steps} \textbf{Products per step, chains and alignment bits.}
        To check whether steps are formed as for bf16 and fp16, we set $c=1$
        and $p_{\ell}=h$ at $\ell=0$ and at $\ell=i>0$. We obtain $d=1$ for
        every $i$, so no two products are added exactly together with $c$:
        either each step holds a single product, or there are no extra
        alignment bits.
        To separate the two cases, we set $c=\pm1$ and a single nonzero
        product $p_{\ell}=\pm(h+\pw{-i})$, for $i=25,\dots,30$ and
        $\ell=0,\dots,7$.
        For even $\ell$, we obtain $d=1+g$ for $i\le27$ and $d=1$ for
        $i\ge28$: $p_{\ell}$ is added to $c$ in one step, with 4 extra bits. 
        For odd $\ell$, we obtain $d=1+g$
        for all $i$: $p_{\ell}$ meets $c$ only in a correctly rounded
        addition, that is, in the join of two chains. On the negative axis,
        $d=-(1+g)$ for all $i$ and $\ell$: a negative term with bits beyond $27$ fractional bits in
        RD (towards $-\infty$) increases in magnitude.
        To confirm the split, we set $c=h+\pw{-30}$ and $p_{\ell}=1$ for one
        $\ell$ at a time. We obtain $d=1$ for even $\ell$ and $d=1+g$ for
        odd $\ell$, so $c$ is combined in a step with the even-indexed
        products (chain $X$), while the odd-indexed products form chain $Y$,
        which meets $c$ only in the join. If two consecutive products shared a
        step with $c$, both $\ell$ and $\ell+1$ would give $d=1$ for some
        even $\ell$.
        Finally, with $c=1$, $p_0=h+\pw{-26}$ and $p_2=-\pw{-26}$, we obtain
        $d=1+u$. If $p_0$ and $p_2$ were in one step, $\pw{-26}$ would cancel
        and leave the tie $1+h$, giving $d=1$. Hence $p_0$ and $p_2$ are in
        different steps: chain $X$ holds one product per step, with indices
        $0,2,4,6$, and chain $Y$ with indices $1,3,5,7$.
        For added surety on the alignment bits, we set $c=h(1+\pw{-i})$ with
        $p_0=1$, and $c=1$ with $p_0=(1+\pw{-i})h$. The $p_0$ is first lost at
        $i=4$ in both cases, so the total fractional bits are $27$ (4 extra bits),
        as is in the case of bf16/fp16.

  \item\label{tf:cancel} \textbf{Cancellation of addends.}
        Cancellation depends on the order of the terms. With $c=1$, $p_0=-1$
        and $p_{\ell}=\pm\pw{-i}$ for $i=\{26,28,30,40\}$, where $\ell=1$
        (chain $Y$) or $\ell=2$ (chain $X$), we obtain the exact result
        $d=\pm\pw{-i}$, because $c$ and $p_0$ cancel in step~0 before the
        small term is added. If instead the small term comes first,
        $p_0=\pm\pw{-i}$, and $-1$ is placed at $\ell=1$ or $\ell=2$, we
        obtain $d=0$: step~0 rounds $1\pm\pw{-i}$ to $1$ in fp32, and the
        small term is lost before the 1s cancel. With bf16 inputs, $1$, $-1$ and the small term are added in the same
step, so their order does not matter; with tf32, each step adds a single
product, so the small term survives only if the two 1s have already
cancelled.



  \item\label{tf:rest} \textbf{Remaining features.}
        The remaining tests give the same outcomes as for bf16: special
        values (Test~\ref{it:special}); exact products beyond the fp32 range,
        here observed with the product and $c$ in the same step, and overflow
        of the result (Test~\ref{it:prod-ovf} and~\ref{it:res-ovf});
        unnormalised products aligned on $e_a+e_b$
        (Test~\ref{it:denorm-prod}); each term rounded down on its own with no
        sticky bit (Test~\ref{it:below-grid}); and chains that run forward
        and are joined by a correctly rounded addition
        (Test~\ref{it:chains}).
\end{enumerate}

Algorithm~\ref{alg:dpas-tf32} summarises the behaviour of the XMX cores with tf32 inputs. The structure is the same as for bf16 and fp16, two chains joined by a correctly rounded addition, but each step adds only one product, so chain $X$ holds $c$ and the even-indexed products and chain $Y$ the odd-indexed ones.

\begin{algorithm}[t]
\caption{One DPAS instruction (tf32 inputs, $k=8$) for one output
element. $\mathrm{RNE}(\cdot)$ rounds to fp32, ties to even}
\label{alg:dpas-tf32}
\begin{algorithmic}[1]
\Require $a,b\in\text{fp32}^{8}$, $c\in\text{fp32}$
\Ensure $d\in\text{fp32}$, the accumulator $c$ of the next DPAS
\State Truncate $a_\ell,b_\ell$ to tf32 (drop the low 13 bits)
  \Comment{RZ}
\State Flush subnormal $a_\ell,b_\ell$ and a subnormal $c$ to zero
\State $e_{p_\ell}=e_{a_{\ell}}+e_{b_{\ell}}$,~$s_{p_\ell} \gets s_{a_\ell} s_{b_\ell}$:~ $\ell=0,\dots,7$
\State $X \gets c$, \quad $Y \gets 0$
  \Comment{chain heads}
\For{$\ell=0$ \textbf{to} $7$}
  \Comment{one product per step}
  \State $\sigma \gets X$ if $\ell$ even, else $\sigma \gets Y$
  \State $e_{\max}=\max\{e_{\sigma},e_{p_{\ell}}\}$ \Comment{$e_{\sigma=0}=-\infty$}
  \State Align $\{s_{\sigma},s_{p_{\ell}}\}$ w.r.t.\ $e_{\max}$
  \State RD significands to 27 frac.\ bits
    \Comment{$\neab=4$}
  \State $s_{\sigma}\gets~$acc.\ shifted and rounded significands
  \State $\sigma \gets \mathrm{FTZ}(\mathrm{RNE}(s_{\sigma}\times 2^{e_{\max}}))$
  \State $X \gets \sigma$ if $\ell$ even, else $Y \gets \sigma$
\EndFor
\State $d \gets \mathrm{FTZ}(\mathrm{RNE}(X+Y))$
  \Comment{correctly rounded join}
\State \Return $d$
\end{algorithmic}
\end{algorithm}

\subsection{4th Gen. Xeon (Sapphire Rapids)}
\label{sec:amx-bf16-spr}

Here we used an Intel Xeon CPU Max~9462 (Sapphire Rapids). Its AMX units support bf16 and
int8 inputs, through \texttt{TDPBF16PS} and
\texttt{TDPBSSD} instruction, but not fp16; the fp16 instruction \texttt{TDPFP16PS}
was added in the 6th generation (Granite Rapids).
An AMX tile is a two-dimensional register of up to 16 rows, each of up to
64 bytes.
The instruction \texttt{TDPBF16PS} (\emph{tile dot product of bf16 pairs,
accumulated into packed single precision}) computes $D = AB + C$, a
$16\times16$ fp32 matrix, with the inner dimension of $AB$, $k=32$, containing 32 bf16 values per row/column of $A/B$, respectively.
Each 32-bit word of
$A$ and $B$ holds a bf16 pair~\cite{intel-sdm}, so the products are
processed in pairs.
We first determine the features that do not depend on how the products are
accumulated, using at most one nonzero product, and then use these to
determine the accumulation structure.
\begin{enumerate}
  \item\label{amx:nan} \textbf{NaN and infinity.}
        With $b_0=1$, $c=0$ and the bf16 NaNs $a_0=$ \hx{0x7FC1},
        \hx{0xFFC1}, \hx{0x7F81} and \hx{0x7FAB}, we obtain
        \hx{0x7FC10000}, \hx{0xFFC10000}, \hx{0x7FC10000} and
        \hx{0x7FEB0000}: the sign and payload of an input NaN are kept, and a
        signalling NaN is quieted. With $a_0=b_0=1$ and $c=$
        \hx{0x7FC12345}, \hx{0xFFC00000} and \hx{0x7F800001}, we obtain
        \hx{0x7FC12345}, \hx{0xFFC00000} and \hx{0x7FC00001}: a NaN in $c$ is
        propagated in the same way. An invalid operation, $a_0=\infty$,
        $b_0=0$, or $c=+\infty$ with $a_0=-\infty$, $b_0=1$, gives the default
        NaN \hx{0xFFC00000}, as for other x86 floating-point instructions.

  \item\label{amx:daz-ab} \textbf{Subnormal inputs support.}
        With $a_0=\pw{-127}$ (a bf16 subnormal), $b_0=\pw{126}$ and $c=0$,
        whose exact product is $0.5$, we obtain $d=0$. Hence subnormal bf16
        inputs are read as zero.

  \item\label{amx:round} \textbf{Rounding mode.}
        We set $c=1$ and
        $p_0=0.5g$, $0.75g$, $0.25g$; $c=1+g$ and $p_0=0.5g$; and the
        negated cases $c=-1$, $p_0=-0.5g$, $-0.75g$, $-0.25g$ and $c=-(1+g)$,
        $p_0=-0.5g$.
        We obtain $1$, $1+g$, $1$, $1+2g$, $-1$, $-(1+g)$, $-1$ and $-(1+2g)$.
        These results show RNE with ties-to-even.

  \item\label{amx:daz-c} \textbf{Subnormal $c$}
        With $c=\pw{-127}$ and no products, we obtain $d=0$. With
        $c=\pw{-127}$ and $a_0=b_0=\pw{-63}$ (product $\pw{-126}$), we obtain
        $d=\pw{-126}$, whereas keeping $c$ would give the normal number
        $1.5\cdot\pw{-126}$. Hence a subnormal $c$ is also read as zero known as denormals-are-zero (DAZ).

   \item\label{amx:seq} \textbf{Products are accumulated one at a time.}
        With $c=0$ and permuting $1$, $1.5g$ and $1.5g$ among $p_0$, $p_2$ and
        $p_4$, whose exact sum is $1+3g$,
        we obtain $d=1+3g$ for
        $p_0=p_2=1.5g$, $p_4=1$, and $d=1+4g$ otherwise. When the $1$ comes
        first, $1+1.5g$ is a tie that rounds to $1+2g$, and adding the second
        $1.5g$ gives the tie $1+3.5g$, which rounds to $1+4g$; when the $1$
        comes last, the two $1.5g$ add up exactly to $3g$ first. Hence the
        products are added one at a time in increasing $\ell$, with an RNE
        rounding after each addition (the first addition, to zero, is
        exact).
        The same permutations on $p_1$, $p_3$ and $p_5$ give
        identical results.
        Additionally, with $c=0$, $p_0=1$, $p_1=h$ and a second product
        $p_{\ell}=h$, for $\ell=2,\dots,7$, we obtain $d=1$ for even $\ell$
        and $d=1+g$ for odd $\ell$. For odd $\ell$, the two $h$ add up to $g$
        before they meet the $1$; for even $\ell$, the second $h$ meets the
        $1$ first and is lost in a tie. Hence the products with even and with
        odd $\ell$ are accumulated separately, in two chains, $X$ for the even-indexed products and $Y$ for the
odd-indexed ones, which are added at the end.

  \item\label{amx:c} \textbf{Where $c$ is added.}
        With $c=1$, $p_0=h$ and a second product $h$ at $\ell$,
        for $\ell=1,\dots,5$, we obtain $d=1+g$
        for every $\ell$.
        If $c$ was the
        starting value of a chain, the $h$ in that chain would meet $c=1$ on
        its own and be lost for some $\ell$; if $c$ was added to one chain before
        the other, the $h$ in the other chain would be lost for odd $\ell$.
        Hence both chains start from zero, $X+Y$ is formed first, and $c$ is
        added last, in a separate rounded addition.

  \item\label{amx:fused} \textbf{Fused multiply-add.}
        With $c=0$, $a_0=-\pw{64}$, $b_0=\pw{63}$ ($p_0=-\pw{127}$) and
        $a_2=b_2=\pw{64}$ ($p_2=\pw{128}$, above FLT\_MAX), both in the
        even-indexed chain, we obtain $d=\pw{127}$, not $+\infty$.
        With $a_0=b_0=\pw{-63}$ (product $\pw{-126}$) and $a_2=\pw{-70}$,
        $b_2=\pw{-60}$ (product $\pw{-130}$, below the fp32 normal range), we
        obtain $d=\pw{-126}+\pw{-130}$, not $\pw{-126}$.
        A product rounded to fp32 before it is added would give $+\infty$ and
        $\pw{-126}$, respectively. Hence each product enters the chain exactly,
        and each step is a fused multiply-add with a
        single rounding.
        On its own, the product $\pw{-130}$ ($a_0=\pw{-70}$, $b_0=\pw{-60}$,
        $c=0$) gives $d=0$, and $a_0=\pw{-63}$, $b_0=\pw{-64}$ with
        $c=\pw{-126}$ gives $d=\pw{-126}$: a subnormal FMA result is flushed
        to zero (FTZ).

  \item\label{amx:ovf} \textbf{Overflow.}
        With $c=0$, $a_0=b_0=\pw{70}$ and $a_2=\pw{70}$, $b_2=-\pw{70}$
        (products $\pm\pw{140}$ in the even-indexed chain), we obtain $d=+\infty$: the
        first FMA already overflows, so the two products do not cancel. With
        the second product at $\ell=1$ instead (odd lane), we obtain the default
        NaN \hx{0xFFC00000}: $+\infty$ in $E$ meets $-\infty$ in $O$.
        Hence an FMA result above FLT\_MAX overflows to $\pm\infty$
        immediately.
\end{enumerate}

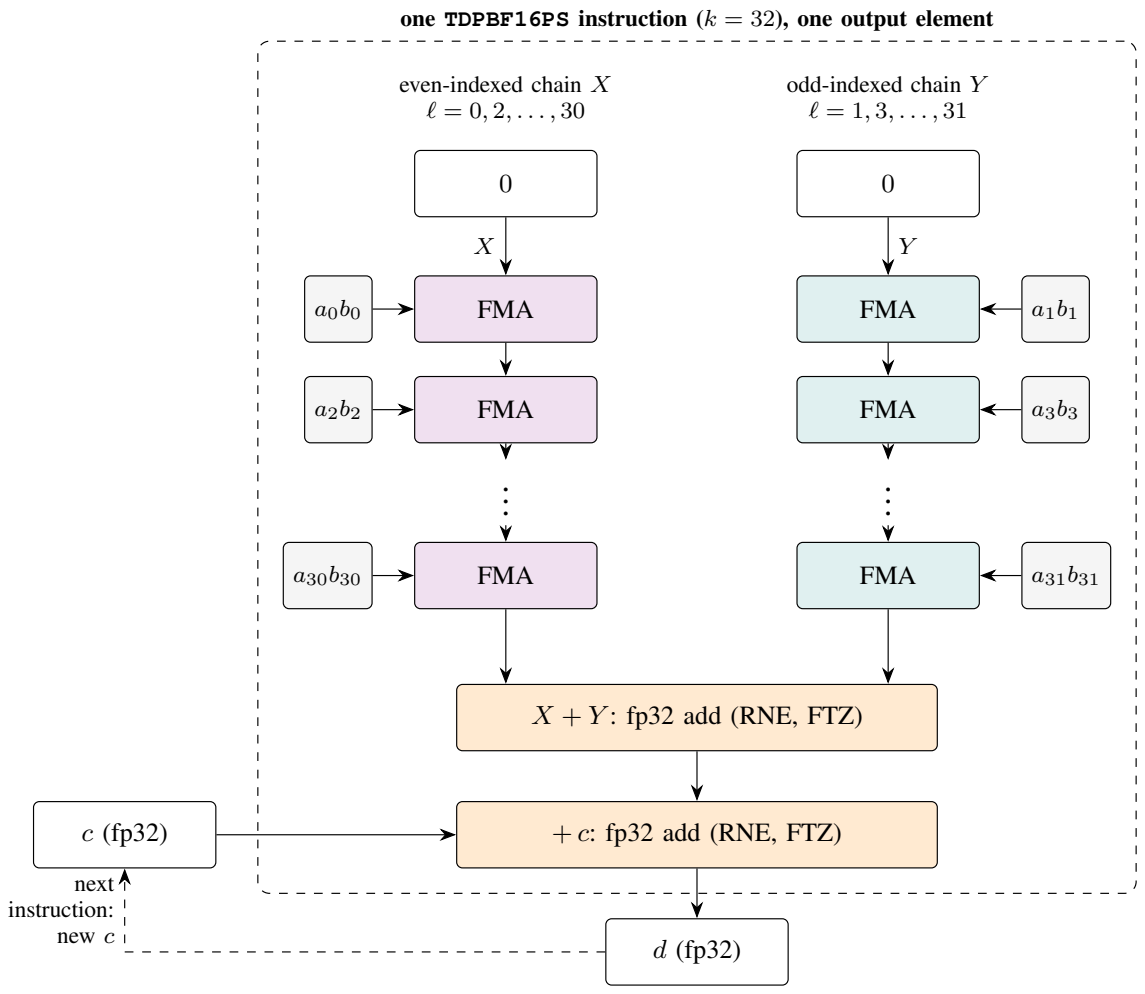
\begin{figure}[htbp]
\centering
\resizebox{0.85\linewidth}{!}{
\begin{tikzpicture}[
  font=\small,
  node distance=4mm and 5mm,
  stp/.style={draw, rounded corners=2pt, minimum width=22mm, minimum height=8mm, align=center},
  se/.style={stp, fill=violet!12},
  so/.style={stp, fill=teal!12},
  prod/.style={draw, rounded corners=2pt, minimum height=8mm, align=center, fill=gray!8, font=\footnotesize},
  jn/.style={stp, minimum width=58mm, fill=orange!18},
  io/.style={stp, fill=white},
  arr/.style={-{Stealth[length=2mm]}},
  darr/.style={-{Stealth[length=2mm]}, dashed}]

  \node[io]                    (E0) {$0$};
  \node[io, right=24mm of E0]  (O0) {$0$};

  \node[se, below=7mm of E0] (e0) {FMA};
  \node[se, below=of e0]     (e1) {FMA};
  \node[below=2mm of e1, font=\large] (ed) {$\vdots$};
  \node[se, below=2mm of ed] (e3) {FMA};

  \node[so, below=7mm of O0] (o0) {FMA};
  \node[so, below=of o0]     (o1) {FMA};
  \node[below=2mm of o1, font=\large] (od) {$\vdots$};
  \node[so, below=2mm of od] (o3) {FMA};

  \node[prod, left=of e0] (pe0) {$a_0b_0$};
  \node[prod, left=of e1] (pe1) {$a_2b_2$};
  \node[prod, left=of e3] (pe3) {$a_{30}b_{30}$};

  \node[prod, right=of o0] (po0) {$a_1b_1$};
  \node[prod, right=of o1] (po1) {$a_3b_3$};
  \node[prod, right=of o3] (po3) {$a_{31}b_{31}$};

  \node[jn, below=9mm of $(e3.south)!0.5!(o3.south)$] (J)
       {$X + Y$: fp32 add (RNE, FTZ)};
  \node[jn, below=6mm of J] (JC) {$+\,c$: fp32 add (RNE, FTZ)};
  \node[io, anchor=east] (C) at ($(pe3.west |- JC)+(-8mm,0)$) {$c$ (fp32)};
  \node[io, below=6mm of JC] (D) {$d$ (fp32)};

  \draw[arr] (E0) -- node[left, font=\footnotesize] {$X$} (e0);
  \draw[arr] (O0) -- node[right, font=\footnotesize] {$Y$} (o0);
  \draw[arr] (e0) -- (e1);  \draw[arr] (e1) -- (ed);  \draw[arr] (ed) -- (e3);
  \draw[arr] (o0) -- (o1);  \draw[arr] (o1) -- (od);  \draw[arr] (od) -- (o3);
  \foreach \i in {0,1,3} {
    \draw[arr] (pe\i) -- (e\i);
    \draw[arr] (po\i) -- (o\i);
  }
  \draw[arr] (e3.south) -- (e3.south |- J.north);
  \draw[arr] (o3.south) -- (o3.south |- J.north);
  \draw[arr] (J) -- (JC);
  \draw[arr] (C) -- (JC);
  \draw[arr] (JC) -- (D);

  \draw[darr] (D.west) -| (C.south)
        node[pos=0.75, left, font=\footnotesize, align=right] {next\\instruction:\\new $c$};

  \node[font=\footnotesize, above=2mm of E0.north, align=center] (LE) {even-indexed chain $X$\\$\ell = 0, 2, \dots, 30$};
  \node[font=\footnotesize, above=2mm of O0.north, align=center] (LO) {odd-indexed chain $Y$\\$\ell = 1, 3, \dots, 31$};

  \begin{scope}[on background layer]
    \node[draw, dashed, rounded corners=4pt, inner sep=3mm,
          fit=(LE)(LO)(pe0)(po0)(pe3)(po3)(J)(JC),
          label={[font=\footnotesize\bfseries]above:one \texttt{TDPBF16PS} instruction ($k=32$), one output element}] {};
  \end{scope}

\end{tikzpicture}%
}
\caption{The two chains inside one \texttt{TDPBF16PS} instruction. The products with even index (the first element of each bf16
pair) are accumulated in the chain $X$, and those with odd index in the chain $Y$; both chain start from $0$ and run forward as chains of fp32 FMAs,
each rounded to nearest even. The chains are then added, and $c$ is added
last, each in a separate rounded fp32 addition. The result $d$ is the
accumulator $c$ of the next instruction.}
\label{fig:amx-lanes}
\end{figure}

Our findings based model illustrated in Figure~\ref{fig:amx-lanes} coincides with the
pseudocode of \texttt{TDPBF16PS} in~\cite{intel-sdm}.

\subsection{5th Gen. Xeon (Emerald Rapids)}
\label{sec:amx-bf16}
We repeated the tests on an Intel(R) Xeon(R) Platinum 8558, a 5th Gen Intel
Xeon Scalable processor (Emerald Rapids). Like the 4th Gen, it supports AMX
with bf16 inputs (\texttt{TDPBF16PS}) but not fp16 inputs: the AMX-FP16
instruction \texttt{TDPFP16PS} raises an illegal-instruction fault. All tests
give the same results as on the 4th Gen.

\subsection{6th Gen. Xeon (Granite Rapids)}
Here we tested an Intel(R) Xeon(R) 6960P, a 6th Gen Intel Xeon
processor (Granite Rapids). With bf16 inputs (\texttt{TDPBF16PS}), the
behaviour is identical to that of the 4th Gen (Section~\ref{sec:amx-bf16-spr}).
This generation also supports fp16 inputs through the AMX-FP16 instruction
\texttt{TDPFP16PS}. Its accumulation structure is identical to that of
\texttt{TDPBF16PS} (two chains of fp32 FMAs, $X+Y$, then $c$), except that
fp16 subnormal inputs are used rather than read as zero. This agrees with
the documentation~\cite{intel-sdm}. Every fp16 subnormal, the smallest
being $\pw{-24}$, becomes a normal fp32 number after conversion, so the
fp32 FMA with DAZ never flushes it. A bf16 subnormal, by contrast, remains
an fp32 subnormal and is flushed.

\section{Comparison Between GPUs Matrix Multiplier Units}  
The XMX cores differ from NVIDIA tensor cores in several respects. We find
no two-chain structure in tensor cores, which keep at most $\neab=2$ extra
alignment bits and truncate the shifted-out bits~\cite{fkmm_nvidia_tc},
whereas the XMX cores keep $\neab=4$ and round the aligned terms toward
$-\infty$. Both observations are consistent with truncation: if the
aligned significands are held in sign-magnitude form, as appears to be
the case in NVIDIA tensor cores, truncation rounds toward zero; if they
are held in two's complement, as we conjecture for the XMX cores,
truncation rounds toward $-\infty$.
The multi-term alignment block is also smaller: two products with bf16 and
fp16 inputs and one with tf32, against at least four in the Volta and
Ampere tensor cores. The XMX cores are closer to the AMD CDNA~3 matrix
cores, which also round the aligned terms down and round the final result
to nearest~\cite{khattak2026amd}. Unlike the XMX cores, however, CDNA~3
adds $c$ only after the product sum, rounds the shifted $c$ and product
sum to 24 and 31 fractional bits, respectively, rounds the sum once more
before the final rounding, and supports subnormals. Table~\ref{tab:vendor-comparison}
summarises these differences.

\begin{table*}[t]
\centering
\caption{Numerical features of matrix multiplier units for fp16/bf16 inputs in
NVIDIA, AMD and Intel GPUs (and Intel Xeon CPUs).}
\label{tab:vendor-comparison}
\footnotesize
\renewcommand{\arraystretch}{1.25}
\setlength{\tabcolsep}{4pt}
\begin{tabularx}{\textwidth}{@{}>{\raggedright\arraybackslash}p{2.35cm}
    >{\centering\arraybackslash}p{1.0cm}
    >{\raggedright\arraybackslash}X
    >{\raggedright\arraybackslash}p{2.6cm}
    >{\raggedright\arraybackslash}p{1.45cm}
    >{\raggedright\arraybackslash}p{2.25cm}
    >{\raggedright\arraybackslash}p{2.2cm}@{}}
\toprule
Unit & $k$\textsuperscript{a} & Accumulation of a block & Alignment
     & Rounding\textsuperscript{c} & Where $c$ enters\textsuperscript{d} & Subnormals \\
\midrule
V100 & $4$, $-$, $-$ & a single multi-term addition of all products including $c$
     & to $e_{\max}$\textsuperscript{b}, RZ, with $\neab=0$ & RZ & with the products & kept \\
A100, A2, A30, Ada, L40S & $8$, $8$, $4$ & as V100 & to $e_{\max}$, RZ, with $\neab=1$
     & RZ & with the products & kept \\
H100, H200, B200 & $16$, $16$, $8$ & as V100 & to $e_{\max}$, RZ, with $\neab=2$
     & RZ & with the products & kept \\
\midrule
MI100 (CDNA\,1) & $4$, $2$, $-$  & exact sum of the block, rounded once
     & exact (no bits lost) & RNE & with the products & kept \\
MI210, MI250 (CDNA\,2) & $4$, $4/2$, $-$
     & pairwise: $\mathrm{fl}(c + \mathrm{fl}(\mathrm{fl}(p_1{+}p_2) + \mathrm{fl}(p_3{+}p_4)))$
     & exact in each addition & RNE after every addition & last & flushed \\
MI300A, MI300X (CDNA\,3) & $8$, $8$, $4$
     & a multi-term addition of $k-$products without normalisation; then $c$ is added
       with RD, and the sum is RD to 31 fract. bits
     & products: to $e_{\max}$, RZ, with $\neab=1$; product sum $+\,c$ with RD
     & RNE & product sum is computed and kept nonormalised and then c is added & kept \\
\midrule
Data Center GPU Max 1550 (XMX) & $16$, $16$, $8$
     & two interleaved chains of fused steps of 2 products (tf32: 1), joined by
       a correctly rounded addition
     & per step to $e_{\max}$ of the step, RD of each term, with $\neab=4$
     & RNE after every step and the join & start of the first chain ($X$)
     & bf16/tf32 inputs, $c$ and results flushed; fp16 inputs kept \\
Xeon Gen 4--6 (AMX) & $32$, $32$, $-$
     & two lanes (even/odd $\ell$) of fp32 FMAs, then even $+$ odd, then $+\,c$
     & exact (FMA) & RNE after every FMA and addition & last
     & inputs (except fp16) and outputs flushed \\
\bottomrule
\end{tabularx}

\smallskip
\begin{minipage}{\textwidth}
\footnotesize
\textsuperscript{a}\,$k$: number of products added per block (fp16,bf16,tf32).\quad
\textsuperscript{b}\,$e_{\max}$: largest exponent among the terms of a block;
$\neab$: number of extra alignment bits.\quad
\textsuperscript{c}\,RZ: round towards zero (truncation);\quad
\textsuperscript{d}\,where $c$ enters: \emph{with the products} means
that $c$ is treated as one more term and added together with the products
in the same multi-term addition (early accumulation); \emph{last} means
that a block of products is added first, the sum may or may not be
normalised, and $c$ is then added to it (late accumulation). RD: round towards
$-\infty$; RNE: round to nearest, ties to even.
\end{minipage}
\end{table*}

\section{Model Validation and Statistical Confidence}

After the features had been determined by the test vectors, we compared each model with the hardware on random ensembles generated similarly to Algorithm~3 of~\cite{khattak2026amd} and report the statistical bounds on mismatch probability. 
Each element of $a$ and $b$ has the form
$s\cdot 2^{e}$, where\\
\textbullet~~the exponent $e$ is drawn uniformly from $[-14,15]$ for fp16 and $[-126,127]$ for bf16/tf32 input format and fp32 for $c$; and\\
\textbullet~~the significand $s$ is drawn uniformly from
$[-2+2^{-f+1},\, 2-2^{-f+1}]$, with f=11$ for fp16/tf32$, $f=8$ for bf16, and $f=24$ for accumulator term (precision of the input format).

Sampling the exponent uniformly, rather than
the value, avoids the bias towards large exponents and exercises
alignment shifts over the whole range. The generator is
\texttt{mt19937} with seed~0, and the hardware computes one dot product
per kernel launch.
With $N_{\mathrm{ens}} = 10^6$ dot products, no mismatches were observed: the results of the model and hardware agree bit for bit.
To quantify the confidence in this validation, we use the Bayesian bound derived in~\cite{khattak2026amd}. Assuming a uniform prior distribution for the mismatch probability $p$, and observing zero mismatches in $N_{\mathrm{ens}}$ independent trials, the posterior probability density is
\[
\pi(p\mid N_{\mathrm{ens}},0)
=
(N_{\mathrm{ens}}+1)(1-p)^{N_{\mathrm{ens}}}.
\]
The upper bound $p_\epsilon$ at confidence level $1-\epsilon$ is obtained by integrating this posterior density and solving for $p_\epsilon$ gives
\[
p_\epsilon
=
1-\epsilon^{\frac{1}{N_{\mathrm{ens}}+1}}.
\]
For $N_{\mathrm{ens}}=10^6$ and $\epsilon=10^{-6}$, this yields
\[
p_\epsilon
=
1-(10^{-6})^{1/1000001}
\approx 1.38\times10^{-5}.
\]
Thus, with confidence $1-10^{-6}$, the probability of a mismatch under the specified random sampling distribution is bounded above by approximately $1.38\times10^{-5}$.

\section{Accumulation bias in long dot products}\label{sec:dot-bias}

To see when the differences in the low-order bits matter, we compute a dot
product $d = x^{\mathrm{T}}y$ of length $k$ with non-negative entries, as
occurs in Gram matrices of vectors with non-negative components, norms,
reductions with a vector of ones and softmax denominators. We use the
bit-accurate models of the Intel PVC XMX (this work), the NVIDIA
B200~\cite{fkmm_nvidia_tc} and the AMD MI300X~\cite{khattak2026amd}. The
entries of $x$ and $y$ are drawn uniformly from $[0,1)$ and rounded to fp16
or bf16. The products are exact in fp64, and the reference $d$ is computed
with compensated summation~\cite{ogita2005}, so its relative error is
negligible. Each model computes $\hat d = x^{\mathrm{T}}y$ in blocks,
passing the fp32 result of each block on as the accumulator of the next.
We also sum the products sequentially in fp32.

We refer to the \emph{bias} of the accumulation, that is, a
systematic error by which $\hat d$ is on average smaller, or larger, than
$d$, rather than scattered around it. A rounding that always moves a value
in the same direction causes a bias: truncation and rounding toward
$-\infty$ both lower a positive value, so with positive terms their
errors add up and $|\varepsilon|$ grows like $kh$, where
$\varepsilon = (\hat d - d)/|d|$ and $h = 2^{-24}$. Round to nearest rounds
in both directions, so its errors partly cancel, and
$|\varepsilon|$ grows like $\sqrt{k}\,h$.

\begin{figure}[t]
  \centering
  \includegraphics[width=\linewidth]{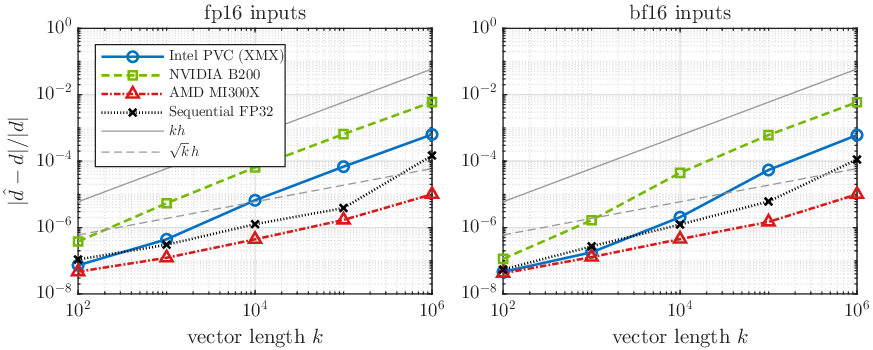}
  \caption{Mean relative error $|\hat d - d|/|d|$ of a dot product of
  length $k$ with entries uniform in $[0,1)$, computed by the bit-accurate
  models of the three matrix cores with fp32 accumulation, and by
  sequential fp32 summation. 
  The grey lines are $kh$ and $\sqrt{k}h$ with $h = 2^{-24}$.}
  \label{fig:dot-bias}
\end{figure}

Figure~\ref{fig:dot-bias} shows the mean of $|\varepsilon|$ over $100$
random vectors for $k = 10^2,\dots,10^6$. On the NVIDIA B200,
$|\varepsilon|$ grows linearly in $k$, about ten times below $kh$, and
reaches about $6\times 10^{-3}$ for both formats at $k=10^6$. This agrees
with the truncation in its accumulation~\cite{fkmm_nvidia_tc}. On the
Intel PVC, the bias is about ten times smaller, reaching about
$6\times 10^{-4}$. The aligned significands are rounded down to 27
fractional bits, i.e.\ to $1/16$ of an fp32 ulp, and each step is then
rounded to nearest. As the sum grows, more bits of each product lie
beyond these 27 fractional bits, and the error rises above $\sqrt{k}\,h$.
This happens sooner for fp16, whose products have 22 significant bits
against 16 for bf16: the error exceeds $\sqrt{k}\,h$ from about $k=10^4$
for fp16, but only between $k=10^4$ and $10^5$ for bf16. The accumulation
of the AMD MI300A/X also rounds down, to 31 fractional bits, i.e.\ to
$1/256$ of an fp32 ulp, which is 16 times finer than on the PVC, and
only once per block of $8$ products. The resulting bias is smaller than
the errors of the round to nearest at the end of each block, so
$|\varepsilon|$ grows like $\sqrt{k}\,h$, stays below that of sequential
fp32 for all $k$ tested, and reaches only about $10^{-5}$ at $k=10^6$.

Hence, for non-negative terms, results on the B200 and, to a lesser extent,
on the PVC are systematically too small. The MI300A/X also rounds down, but
its bias is much smaller than the rounding noise for $k \le 10^{6}$. Since
the experiment uses only the MATLAB models, it can be reproduced and
extended without access to the GPUs.

\section{Conclusion}
We determined the numerical features of the XMX cores of the Intel Data
Center GPU Max~1550 and of the AMX units of 4th- to 6th-generation Intel
Xeon processors, and built bit-accurate
models that match the hardware on large size random inputs. With bf16 and fp16 inputs, a DPAS instruction accumulates pairs
of products in two interleaved chains, one starting from $c$ and one from
zero; each step aligns its terms with four extra bits, rounds each aligned
term down without a sticky bit, and rounds the sum to fp32, and the chains
are joined by a single correctly rounded addition. With tf32 inputs, the
inputs are truncated and each step adds a single product. Subnormal bf16 and
tf32 inputs, subnormal $c$ and subnormal results are flushed to zero. As a
result, the error of a DPAS depends on the chain in which each product
lands. The AMX units
instead accumulate even- and odd-indexed products in two chains of fp32 FMAs, add the chains, and add $c$ last; this agrees with
Intel's pseudocode and is unchanged across the three generations tested.
The XMX design differs from
both NVIDIA tensor cores and AMD matrix cores, although it shares rounding
down at alignment with AMD CDNA~3. The models are
available in the MATLAB Tensor Core library\footnote{\url{https://github.com/north-numerical-computing/MATLAB-tensor-core}}, and the test vectors can be
applied to future Intel architectures.

\ifreview\else
\section*{Acknowledgment}
We gratefully acknowledge the computing resources provided and operated by the Joint Laboratory for System Evaluation (JLSE) at Argonne National Laboratory. Both authors are funded by the EPSRC grant ref. UKRI151.
\fi

\balance
\bibliographystyle{IEEEtran}
\bibliography{references}

\end{document}